\documentclass[11pt]{article}
\usepackage[T1]{fontenc}
\usepackage[utf8]{inputenc}
\usepackage{lmodern}
\usepackage[a4paper,margin=1in]{geometry}
\usepackage{graphicx}
\usepackage{booktabs}
\usepackage{longtable}
\usepackage{float}
\usepackage{array}
\usepackage[font=small,labelfont=bf]{caption}
\usepackage[hidelinks]{hyperref}
\usepackage{authblk}


\title{Leveraging a fine-tuned time-series foundation model for respiratory signal prediction with a limited number of patients: a feasibility study}
\author{Changhwan~Kim\thanks{Corresponding author: \texttt{chkim514@yuhs.ac}}\hphantom{\textsuperscript{*}}}
\author{Min~Cheol~Han}
\author{Chae-Seon~Hong}
\author{Hojin~Kim}
\author{Ho~Lee}
\author{Dong~Wook~Kim}
\author{Jin~Sung~Kim}
\affil{Department of Radiation Oncology, Heavy Ion Therapy Research Institute, Yonsei Cancer Center,\\ Yonsei University Health System, Yonsei University College of Medicine,\\ Seoul, Republic of Korea}
\date{\vspace{-2.5em}}

\begin{document}
\maketitle

\begin{abstract}
\noindent \textbf{Background:} Respiratory gating and tracking require the respiratory signal to be predicted several hundred milliseconds or more ahead. Conventional predictors must be trained from scratch on respiratory data, and their accuracy decreases when few patients are available. Pretrained time-series foundation models may reduce the number of patients required, but this has not been established for respiratory signal prediction.

\noindent \textbf{Purpose:} This study aimed to determine whether fine-tuning a pretrained time-series foundation model provides accurate respiratory signal prediction with a limited number of training patients.

\noindent \textbf{Methods:} The public RespDB database was used with its official patient-separated split (215, 84, and 117 patients for training, validation, and testing). Twelve prediction methods were compared at prediction horizons of 480, 920, and 1360 ms: methods without respiratory training (including zero-shot Chronos-2), predictors trained from scratch on RespDB (including long short-term memory [LSTM], gated recurrent unit [GRU], and PatchTST networks), and Chronos-2 fine-tuned on RespDB or trained from random initialization. In addition, the fine-tuned model and the GRU, the most accurate predictor trained from scratch, were trained on 22, 54, and 108 patients. The patient-equal mean root-mean-square error (RMSE) and record-level 99th-percentile error (P99) were evaluated, and differences were assessed with Bonferroni-adjusted bootstrap confidence intervals.

\noindent \textbf{Results:} With all 215 training patients, the fine-tuned model had the lowest RMSE of the 12 prediction methods (0.653, 1.246, and 1.576 mm at 480, 920, and 1360 ms, respectively). This was lower than that of the zero-shot model by 30.9, 26.2, and 23.7\%, than that of the same architecture trained from random initialization by 13.5, 8.7, and 6.9\%, and than that of the GRU by 5.9, 5.1, and 3.9\% (all statistically significant), whereas its P99 was similar to that of the GRU. With 22 training patients, its RMSE was 13.9, 11.6, and 10.2\% lower than that of the GRU trained on the same patients and corresponded to that of the GRU trained on approximately 113, 139, and 119 patients. The model fine-tuned on 108 patients had a lower RMSE than the GRU trained on all 215 patients.

\noindent \textbf{Conclusions:} Fine-tuning a pretrained time-series foundation model provided the most accurate of the 12 compared prediction methods, and its advantage was largest when few training patients were available. It is therefore a practical approach to respiratory signal prediction for institutions with limited respiratory data.

\end{abstract}

\section{Introduction}

Respiratory motion is a major source of geometric uncertainty in radiotherapy of thoracic and abdominal tumors \cite{r1}. Techniques such as respiratory gating and real-time tumor tracking can mitigate this uncertainty by synchronizing beam delivery with the breathing cycle or by continuously repositioning the beam \cite{r1,r2}. However, these techniques require the respiratory signal to be predicted ahead in time for two reasons. First, the time required for signal acquisition, processing, and actuation introduces a system latency between the observed respiratory state and the delivered beam, so that the signal must be predicted several hundred milliseconds ahead to compensate for this delay \cite{r2,r3}. Second, when breathing becomes irregular, e.g., owing to coughing or a sudden change in the breathing amplitude or period, the beam may be delivered while the target is away from its planned position \cite{r1}; if such irregularities could be anticipated in advance, the beam could be held or the delivery adjusted before it becomes inaccurate. Accordingly, respiratory signal prediction has been investigated at horizons ranging from several hundred milliseconds to several seconds \cite{r3,r4,r5}.

Numerous prediction methods have been proposed, ranging from linear extrapolation, regression, and adaptive filters \cite{r6,r7} to neural networks such as long short-term memory (LSTM) networks and Transformers \cite{r3,r8}. However, these approaches have an inherent limitation. One of the significant drawbacks is that each predictor must be trained from scratch using respiratory data collected for that purpose; consequently, the accuracy depends on the number of patients available for training, and the architecture and its hyperparameters must be searched for each data set. In addition, a model trained at one institution is not guaranteed to transfer to other monitoring devices or patient populations. For institutions that cannot collect respiratory recordings from a large number of patients, this requirement is a practical obstacle.

In this context, time-series foundation models offer another possibility. Models such as Chronos-2 \cite{r9} and TimesFM \cite{r10} are pretrained on large and diverse collections of time series and can forecast an unseen series without any task-specific training, which is referred to as zero-shot forecasting. In addition, such a model may be trained further on the respiratory data of patients (fine-tuning), which may provide a higher prediction accuracy. To date, however, the use of time-series foundation models for respiratory signal prediction in radiotherapy has not been intensively studied. Specifically, it is not known (1) how accurate such a model is without any respiratory training, (2) how much domain fine-tuning improves its accuracy, (3) how much of this improvement is attributable to pretraining rather than to the network architecture, and (4) whether respiratory signals can be predicted with high accuracy by leveraging a time-series foundation model even when the available respiratory data are limited.

In this study, we aimed to determine whether fine-tuning a pretrained foundation model provides accurate respiratory signal prediction with a limited number of training patients, using the public RespDB database \cite{r11}. Specifically, Chronos-2 was evaluated without respiratory training, after fine-tuning, and after training of the same architecture from random initialization, and it was compared with conventional predictors, including LSTM, gated recurrent unit (GRU), and PatchTST networks, with all 215 training patients. We also investigated how the accuracy of the fine-tuned model and that of the GRU, which was the most accurate of the conventional predictors, depend on the number of training patients.

\section{Materials and methods}

\subsection{Data and patient partitioning}

In this study, RespDB version 1.0.1 \cite{r11}, an openly released collection of external respiratory signals acquired using the Real-time Position Management system (Varian Medical Systems, Palo Alto, CA, USA), was used. The official patient-separated split was retained: 215 training patients, 84 validation patients, and 117 test patients. Of the 2,511 database entries, eight corrupt entries and one entry without an assigned split were excluded. Each patient has several respiratory records; after the record-length criterion of a previous study \cite{r5} was applied, 1,113, 514, and 726 records were used for training, validation, and testing, respectively. No patient was shared across partitions. All checkpoints, hyperparameters, and model settings were selected using the validation patients only. The study design is shown in Figure~1.

\begin{figure}[tbp]
\centering
\includegraphics[width=0.9\linewidth,alt={Flow diagram of the study: RespDB is split into training, validation, and test sets; twelve prediction methods are trained and evaluated at three horizons.}]{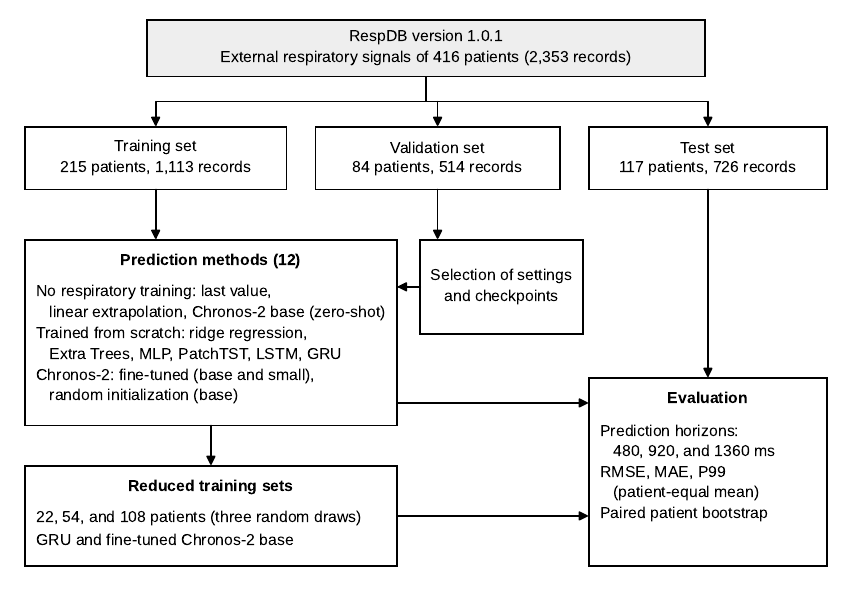}
\caption{Flow of the study.}
\end{figure}

\subsection{Signal processing and prediction task}

The signal processing of a similar previous study that used the same public database \cite{r5} was reproduced. Signals sampled at 25 Hz were limited to a maximum duration of 300 s and smoothed using a whole-record Fourier low-pass filter with a cutoff of 1 Hz; the smoothed signal served as the prediction target. The model input was the same signal contaminated with synthetic white noise at a nominal signal-to-noise ratio of 27 dB. Each record was scaled using the range of its first 20 s (500 samples), and errors were converted to millimeters.

At each forecast origin, the predictors forecast the next 34 samples (1360 ms). The errors are reported at 12, 23, and 34 samples ahead, corresponding to prediction horizons of 480, 920, and 1360 ms. Forecasting started once the first 20 s (500 samples) of a record had been observed, which is the interval used for the scaling described above. All methods were evaluated on identical origins, which yielded 1,974,376 origins across the 726 test records.

\subsection{Respiratory signal predictors}

Twelve prediction methods were classified into three groups and compared (Table~1).

\begin{table}[tbp]
\centering
\caption{Prediction methods compared in this study.}
\small
\begin{tabular}{>{\raggedright\arraybackslash}p{6.0cm}>{\raggedright\arraybackslash}p{4.6cm}>{\centering\arraybackslash}p{1.9cm}>{\centering\arraybackslash}p{2.2cm}}
\toprule
\textbf{Method} & \textbf{Respiratory training} & \textbf{Input length (samples)} & \textbf{Models} \\
\midrule
\multicolumn{4}{@{}l}{\textit{No respiratory training}} \\
Last value (no prediction) & None & 1 & -- \\
Linear extrapolation & None & 4 & -- \\
Chronos-2 base, zero-shot & None (pretrained weights) & 1,000 & 1 \\
\addlinespace[4pt]
\multicolumn{4}{@{}l}{\textit{Predictors trained from scratch on RespDB}} \\
Ridge regression & From scratch & 1,000 & 1 \\
Extra Trees & From scratch & 250 & 1 \\
MLP & From scratch & 250 & 3 (forecasts averaged) \\
PatchTST & From scratch & 1,000 & 3 \\
LSTM & From scratch & 1,000 & 3 \\
GRU & From scratch & 1,000 & 3 \\
\addlinespace[4pt]
\multicolumn{4}{@{}l}{\textit{Chronos-2 trained on RespDB (fine-tuning or random initialization)}} \\
Chronos-2 base, random initialization (48,000 updates) & From scratch & 1,000 & 3 \\
Chronos-2 small, fine-tuned (24,000 updates) & Full fine-tuning of pretrained weights & 1,000 & 3 \\
Chronos-2 base, fine-tuned (24,000 updates) & Full fine-tuning of pretrained weights & 1,000 & 3 \\
\bottomrule
\end{tabular}
\end{table}

The first group comprised methods that use no respiratory training data: holding the last value, which corresponds to no prediction; linear extrapolation; and the pretrained Chronos-2 base model \cite{r9} used without weight updates. For the zero-shot model, each input window of 1,000 samples was forecast independently. In this context, zero-shot denotes the absence of weight training on RespDB.

The second group comprised predictors trained from scratch on the RespDB training patients: ridge regression, Extra Trees \cite{r12}, a multilayer perceptron (MLP), PatchTST \cite{r13}, a window-based LSTM \cite{r14}, and a GRU \cite{r15}. For the PatchTST, LSTM, and GRU, the setting was selected in two steps from eight settings per family, which combined the input length (475 or 1,000 samples), width (128 or 256), and learning rate ($3\times10^{-4}$ or $1\times10^{-3}$). First, all eight settings were trained for 24 epochs and compared according to the error on the validation patients; then, only the three settings with the lowest error were trained to completion (at most 160 epochs), and the setting with the lowest validation error among them was used. All three selected models used 1,000 input samples. The selected GRU had two layers of 256 units with a dropout of 0.1 (0.6 million parameters). These networks were trained with noise augmentation, i.e., a new realization of the input noise was drawn for the training windows instead of one fixed realization per record. Their loss was the mean squared error (MSE) over all 34 predicted samples, to which the MSE over a subset of these samples, including those of the reported horizons, was added with equal weight. They were trained until the validation error no longer decreased rather than for a fixed number of updates: the learning rate was halved when the validation error had not improved for five epochs, training was stopped after 20 epochs without improvement, and the weights with the lowest validation error were retained. This criterion ended the training after 65--78 (GRU), 68--97 (LSTM), and 92--124 (PatchTST) of at most 160 epochs. Three seeds were trained for each family. The MLP was trained with the same loss and the same type of criterion under a limit of 80 epochs; three seeds were trained, and the average of the three forecasts was evaluated. The LSTM released together with RespDB \cite{r5,r16} was not included in the comparison, because no weights are available for the 1360-ms horizon used in this study.

The third group was Chronos-2 fine-tuned on the RespDB training patients. For full fine-tuning, all parameters of the base model (119.5 million parameters) and of the small model (27.9 million parameters) were optimized using the quantile loss of the public library, with 1,000 input samples, 34 output samples, 32 windows per update drawn at random origins, a learning rate of $1\times10^{-5}$ decaying linearly to zero, 24,000 updates, and the same noise augmentation as above. The validation loss was evaluated every 500 updates, and the checkpoint with the lowest validation loss was used (17,500--24,000 updates for the base model). In addition, to separate the contribution of the pretrained weights from that of the architecture, the base model was also trained from random initialization with the same data, input, loss, and evaluation procedure. For this model, a learning rate of $3\times10^{-4}$ and 48,000 updates were used, which were selected on the validation patients. Three seeds were also trained for each method of this group.

Chronos-2 outputs quantiles of the predictive distribution (21 levels from 0.01 to 0.99) and not a single value. The point forecast of every Chronos-2 model was the mean of the predictive distribution, computed from the predicted quantiles by trapezoidal integration of the quantile function. The mean was selected on the validation patients in preference to the median, which is the customary point forecast of this model, because the mean minimizes the squared error, on which the RMSE is based and with which the conventional networks were trained.

The length of the past signal used by each prediction method (input length) was selected for each method according to the error on the validation patients from candidates of up to 1,000 samples (40 s) (Table~1). For the PatchTST, LSTM, GRU, and the three Chronos-2 models trained on RespDB, the error of each individually trained model was computed first and then averaged across the three models; forecasts were not ensembled.

\subsection{Number of training patients}

To determine how the accuracy of respiratory prediction depends on the amount of respiratory data used for training, whether a sufficient prediction accuracy can be obtained with a small number of patients, and whether a foundation model is of help in that situation, the fine-tuned Chronos-2 base model and the GRU were trained on subsets of the training patients. The GRU was selected for this comparison because it was the most accurate of the predictors trained from scratch when all 215 training patients were used (Table~2). Subsets containing 10, 25, and 50\% of the training patients (22, 54, and 108 patients) were drawn at random in a nested manner, i.e., each smaller subset was contained in the larger ones. The draw was repeated three times, and each draw was paired with one training seed, which gave three models for each predictor and subset size. The training settings were those selected on the full training set and were not retuned for the subsets, so that the experiment shows how fixed training settings perform when fewer patients are available. Only the training patients were reduced: the checkpoint of each model was selected with all 84 validation patients, and all models were evaluated on the same 117 test patients. For this experiment, the GRU was trained with a fixed schedule of 22,400 updates at every subset size, including the full training set, and the weights with the lowest validation error were retained; its error with all 215 patients (0.697 mm at 480 ms) therefore differs slightly from that of the GRU described in Section~2.3 (0.694 mm). In addition, the number of patients that the GRU requires to obtain the same accuracy as the model fine-tuned on a small number of patients was estimated. For this purpose, the RMSE values of the GRU trained on 22, 54, 108, and 215 patients were connected by straight lines along the number of patients on a logarithmic scale, and the number of patients at which this line equals the RMSE of the fine-tuned model was read (dotted lines in Figure~4).

\subsection{Evaluation metrics and statistical analysis}

The primary metric was the patient-equal mean RMSE: the RMSE was computed within each record, averaged over the records of each patient, and then averaged over the 117 test patients. The mean absolute error (MAE) and the record-level 99th percentile of the absolute error (P99) were summarized in the same manner. In this context, the MAE reflects the typical error, whereas the P99 reflects the infrequent large errors within a record. Because the breathing amplitude differed between records, the RMSE of each record was additionally divided by the breathing amplitude of that record and summarized in the same patient-equal manner (amplitude-normalized RMSE, in percent). The breathing amplitude was defined as the difference between the 95th and the 5th percentiles of the target signal over the evaluated samples.

Differences between prediction methods were evaluated with 95\% confidence intervals that were obtained by a bootstrap over patients (100,000 replicates) and adjusted using the Bonferroni method (Supplementary Table~S1). A difference was regarded as statistically significant when the adjusted confidence interval did not include zero.

\subsection{Computational cost}

The number of parameters, peak GPU memory, and inference latency were measured on a GeForce RTX 3080 graphics processing unit (NVIDIA, Santa Clara, CA, USA) with a Core i9-12900 processor (Intel, Santa Clara, CA, USA) and no concurrent GPU work. Latency was measured for a single forecast origin, from input on the host to all outputs on the host, as the median of 100 synchronized calls following 20 warm-up calls in each of three randomized blocks per model. Training time was recorded for each run.

\section{Results}

\subsection{Accuracy with all training patients}

Figure~2 and Table~2 show the 12 prediction methods trained with all 215 training patients. Without prediction, the patient-equal RMSE was 2.273, 3.804, and 4.717 mm at 480, 920, and 1360 ms, respectively. Without any training on respiratory data, Chronos-2 base reached 0.945, 1.688, and 2.064 mm. This was lower than linear extrapolation (1.773, 3.507, and 4.655 mm) and than ridge regression trained on RespDB (1.146, 2.287, and 2.667 mm), and was comparable to the Extra Trees model trained on RespDB at 480 ms (0.956 mm) and higher at the longer horizons (1.602 and 1.920 mm). However, the zero-shot error was higher than that of every neural network trained on RespDB (0.694--0.791 mm at 480 ms), and it exceeded the error of the GRU by 36, 29, and 26\% at the three horizons. The pretrained model thus provided a usable training-free baseline at the level of classical methods, but it was not a substitute for a predictor trained on respiratory data.

\begin{figure}[tbp]
\centering
\includegraphics[width=\linewidth,alt={Dot plot of the patient-equal mean RMSE of the twelve prediction methods at 480, 920, and 1360 ms on a logarithmic axis.}]{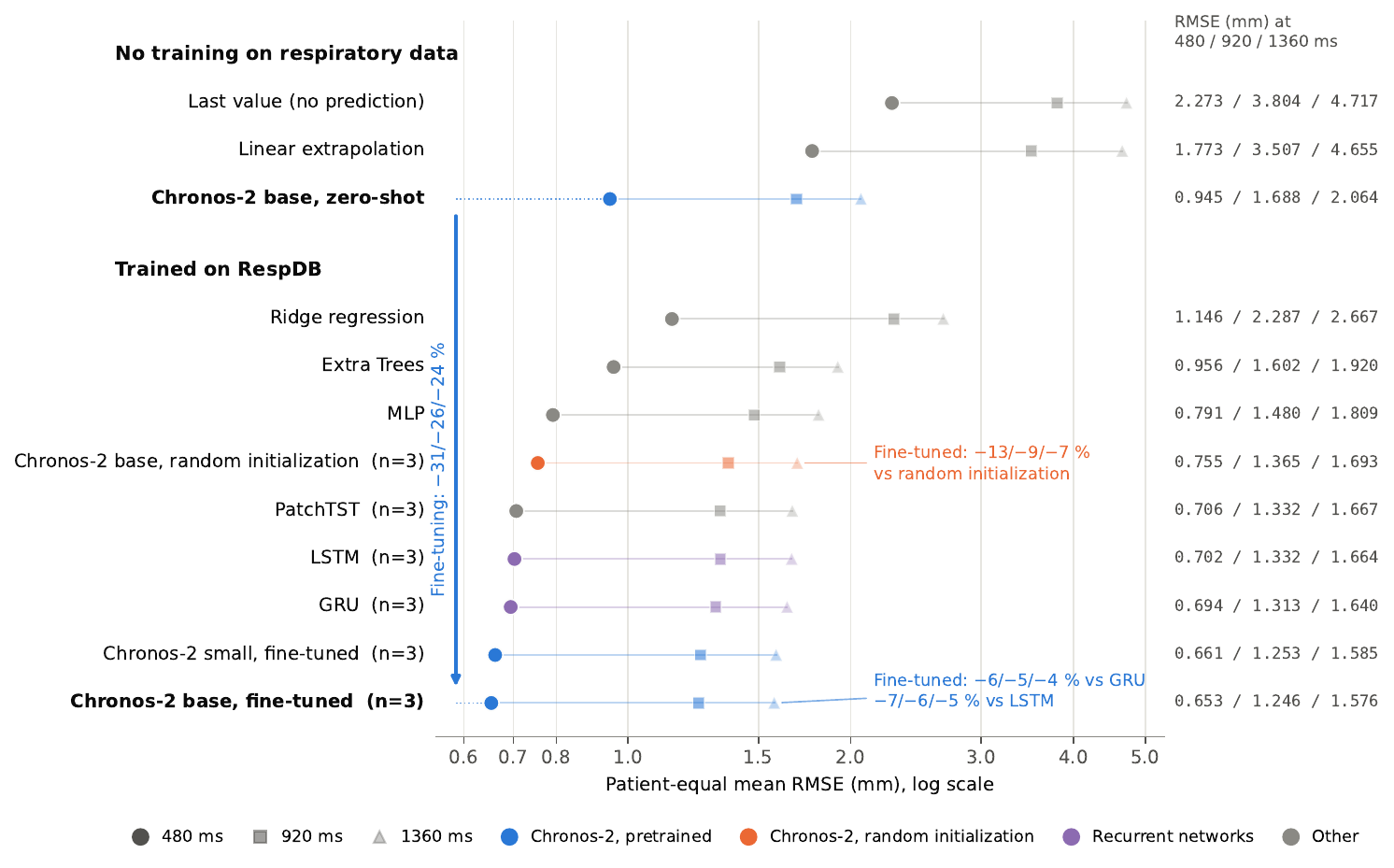}
\caption{Patient-equal mean RMSE of the 12 prediction methods at prediction horizons of 480, 920, and 1360 ms (logarithmic axis). n = 3, mean of three individually trained models.}
\end{figure}

\begin{table}[tbp]
\centering
\caption{Patient-equal mean RMSE, MAE, and record-level 99th-percentile error (P99) of the 12 prediction methods at prediction horizons of 480 / 920 / 1360 ms.}
\footnotesize
\begin{tabular}{>{\raggedright\arraybackslash}p{4.4cm}ccc}
\toprule
\textbf{Method} & \textbf{RMSE (mm)} & \textbf{MAE (mm)} & \textbf{P99 (mm)} \\
\midrule
Last value (no prediction) & 2.273 / 3.804 / 4.717 & 1.881 / 3.202 / 4.029 & 4.657 / 7.451 / 9.021 \\
Linear extrapolation & 1.773 / 3.507 / 4.655 & 1.429 / 2.881 / 3.914 & 4.032 / 7.282 / 9.186 \\
Chronos-2 base, zero-shot & 0.945 / 1.688 / 2.064 & 0.669 / 1.175 / 1.464 & 3.053 / 5.355 / 6.418 \\
Ridge regression & 1.146 / 2.287 / 2.667 & 0.921 / 1.871 / 2.192 & 2.880 / 5.489 / 6.357 \\
Extra Trees & 0.956 / 1.602 / 1.920 & 0.705 / 1.174 / 1.445 & 2.918 / 4.807 / 5.541 \\
MLP & 0.791 / 1.480 / 1.809 & 0.583 / 1.056 / 1.314 & 2.406 / 4.625 / 5.470 \\
PatchTST & 0.706 / 1.332 / 1.667 & 0.503 / 0.926 / 1.188 & 2.295 / 4.335 / 5.181 \\
LSTM & 0.702 / 1.332 / 1.664 & 0.502 / 0.920 / 1.177 & 2.272 / 4.411 / 5.247 \\
GRU & 0.694 / 1.313 / 1.640 & 0.496 / 0.910 / 1.165 & 2.251 / 4.307 / 5.153 \\
Chronos-2 base, random initialization & 0.755 / 1.365 / 1.693 & 0.534 / 0.937 / 1.194 & 2.501 / 4.523 / 5.324 \\
Chronos-2 small, fine-tuned & 0.661 / 1.253 / 1.585 & 0.460 / 0.841 / 1.097 & 2.228 / 4.333 / 5.147 \\
\textbf{Chronos-2 base, fine-tuned} & \textbf{0.653 / 1.246 / 1.576} & \textbf{0.455 / 0.834 / 1.085} & \textbf{2.209 / 4.332 / 5.155} \\
\bottomrule
\end{tabular}
\end{table}

Fine-tuning reduced the RMSE of Chronos-2 base to 0.653, 1.246, and 1.576 mm, that is, by 0.292, 0.442, and 0.488 mm or 30.9, 26.2, and 23.7\% relative to the zero-shot model, which was statistically significant at all three horizons. In addition, the RMSE decreased in every one of the 117 test patients at every horizon. At 480 ms, the MAE decreased from 0.669 to 0.455 mm and the P99 from 3.05 to 2.21 mm.

When the same architecture was trained from random initialization, it reached 0.755, 1.365, and 1.693 mm. The fine-tuned model was lower by 0.102, 0.119, and 0.117 mm (13.5, 8.7, and 6.9\%), and this difference was statistically significant at all three horizons. The fine-tuned model was more accurate in all nine pairings of individually trained models. Moreover, the RMSE of the randomly initialized model was higher than those of the GRU, LSTM, and PatchTST at all three horizons (Table~2), although it was trained for twice as many updates as the fine-tuned model. The accuracy of the fine-tuned model is therefore attributable to the pretrained weights and not to the architecture alone.

After fine-tuning, Chronos-2 base had the lowest patient-equal RMSE and MAE of the 12 prediction methods at all three horizons (Table~2). Its RMSE was lower than that of the GRU by 0.041, 0.067, and 0.064 mm (5.9, 5.1, and 3.9\%), than that of the LSTM by 0.049, 0.086, and 0.088 mm (7.0, 6.5, and 5.3\%), and than that of the PatchTST by 0.053, 0.086, and 0.091 mm (7.5, 6.5, and 5.5\%) at 480, 920, and 1360 ms, respectively, and all nine differences were statistically significant (Supplementary Table~S1). The MAE showed the same direction with a larger relative difference: it was lower than that of the GRU by 8.3, 8.3, and 6.9\%, which was also statistically significant. The P99 of the fine-tuned model was similar to that of the GRU (2.21 vs. 2.25 mm at 480 ms, 4.33 vs. 4.31 mm at 920 ms, and 5.15 vs. 5.15 mm at 1360 ms; differences of $-$1.9, +0.6, and +0.0\%).

These results did not depend on the training seed for the RMSE and the MAE. The patient-equal RMSE of the individually trained models ranged from 0.650 to 0.656 mm for the fine-tuned model and from 0.692 to 0.695 mm for the GRU at 480 ms, and across all nine pairings of the three fine-tuned and three GRU models, the RMSE and MAE were lower for the fine-tuned model in every pairing at every horizon. The fine-tuned model had a lower RMSE than the GRU in 98, 97, and 90\% of the 117 test patients and in 673, 631, and 596 of the 726 test records (93, 87, and 82\%) at the three horizons.

Figure~3 shows the target signal and the predictions at 920 ms of six methods for one test record, in which the differences between the methods are clearly visible. The fine-tuned model had the lowest RMSE among the six shown methods in 596 of the 726 test records (82\%). Over the displayed segment, the RMSE was 2.01 mm without prediction, 0.77--1.27 mm for the four other predictors (1.25 mm for the GRU), and 0.39 mm for the fine-tuned model. Relative to the breathing amplitude of the segment (4.2 mm), the RMSE of the fine-tuned model was 9.4\%.

\begin{figure}[tbp]
\centering
\includegraphics[width=0.78\linewidth,alt={Six stacked time traces of one test record comparing the target signal with the prediction of each of six methods at a horizon of 920 ms.}]{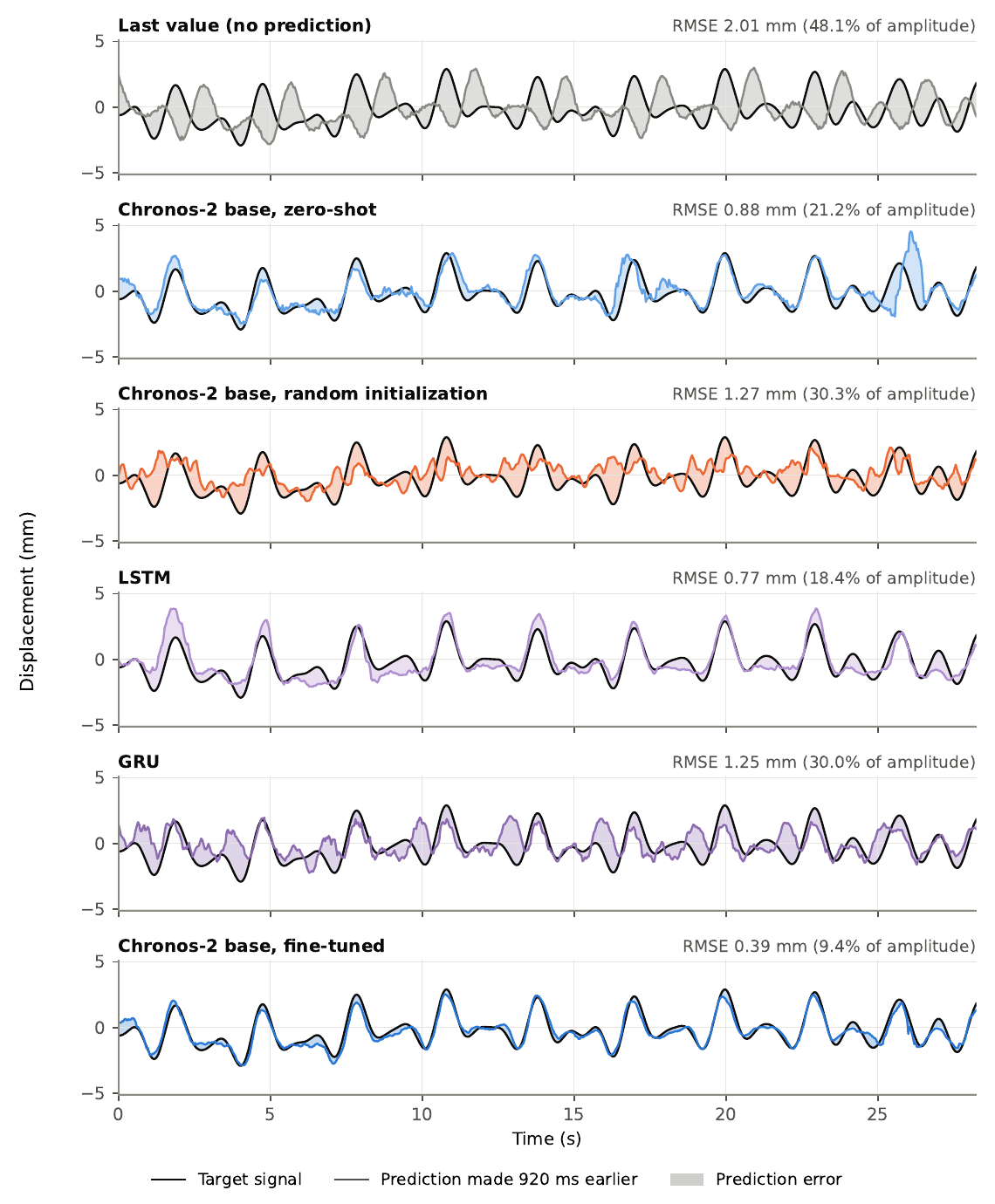}
\caption{Target signal (black) and predictions at a horizon of 920 ms (colored) of six methods for a 28-s segment of one test record. Shaded areas show the prediction errors, and the values are the RMSE over the segment and its ratio to the breathing amplitude of the segment.}
\end{figure}

The breathing amplitude of the 726 test records had a median of 7.8 mm (interquartile range, 5.8--10.2 mm), so that the same error in millimeters corresponded to different fractions of the motion. When the RMSE of each record was divided by its amplitude, the patient-equal mean was 26.1, 43.0, and 52.5\% without prediction, 10.7, 18.9, and 22.9\% for the zero-shot model, 7.9, 14.9, and 18.4\% for the GRU, and 7.4, 14.1, and 17.6\% for the fine-tuned model at 480, 920, and 1360 ms, respectively (Supplementary Table~S2). As in millimeters, the fine-tuned model had the lowest amplitude-normalized RMSE of the 12 prediction methods at every horizon. In summary, the pretrained model was usable without training at the level of classical methods, and fine-tuning made it the most accurate of the 12 prediction methods at every horizon, with an RMSE 3.9--5.9\% lower than that of the GRU when all 215 training patients were used.

\subsection{Number of training patients}

At every number of training patients, the fine-tuned model had a lower RMSE than the GRU trained on the same patients, and all nine differences were statistically significant (Figure~4 and Table~3). At 480 ms, the RMSE of the fine-tuned model was 0.720, 0.701, 0.680, and 0.653 mm with 22, 54, 108, and 215 patients, respectively, compared with 0.837, 0.761, 0.722, and 0.697 mm for the GRU. The difference from the GRU was thus 13.9, 7.9, 5.8, and 6.3\%, respectively; it was approximately twice as large with one-tenth of the training patients as with all of them. The same tendency was confirmed at the longer horizons: the difference with 22 patients was 11.6\% at 920 ms and 10.2\% at 1360 ms, compared with 5.4 and 4.2\% with 215 patients.

\begin{figure}[tbp]
\centering
\includegraphics[width=\linewidth,alt={Three panels showing RMSE against the number of training patients for the fine-tuned Chronos-2 base model and the GRU at 480, 920, and 1360 ms.}]{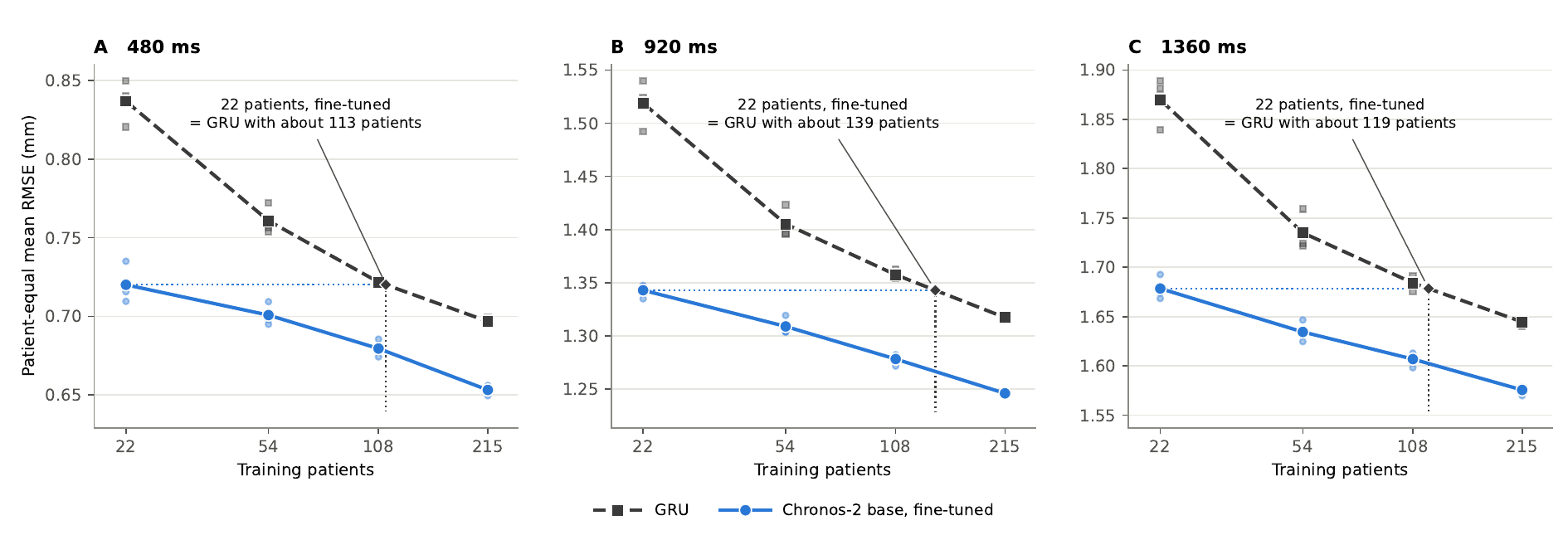}
\caption{Patient-equal mean RMSE of the fine-tuned Chronos-2 base model and the GRU according to the number of training patients at prediction horizons of (A) 480 ms, (B) 920 ms, and (C) 1360 ms. Small symbols show the three repeats. The dotted lines indicate the number of training patients with which the GRU reaches the RMSE of the model fine-tuned on 22 patients.}
\end{figure}

\begin{table}[tbp]
\centering
\caption{Patient-equal mean RMSE of the fine-tuned Chronos-2 base model and the GRU according to the number of training patients.}
\footnotesize
\begin{tabular}{l>{\raggedright\arraybackslash}p{4.1cm}cccc}
\toprule
\textbf{Horizon} &  & \textbf{22} & \textbf{54} & \textbf{108} & \textbf{215} \\
\midrule
480 ms & Chronos-2 base, fine-tuned (mm) & 0.720 & 0.701 & 0.680 & 0.653 \\
 & GRU (mm) & 0.837 & 0.761 & 0.722 & 0.697 \\
 & Difference (\%) & $-$13.9 & $-$7.9 & $-$5.8 & $-$6.3 \\
 & Adjusted 95\% CI (mm) & $-$0.142, $-$0.096 & $-$0.078, $-$0.045 & $-$0.057, $-$0.031 & $-$0.057, $-$0.033 \\
 & GRU patients required to reach the RMSE of the fine-tuned model & 113 & 193 & $>$215 & -- \\
\addlinespace[3pt]
920 ms & Chronos-2 base, fine-tuned (mm) & 1.343 & 1.309 & 1.278 & 1.246 \\
 & GRU (mm) & 1.519 & 1.405 & 1.357 & 1.317 \\
 & Difference (\%) & $-$11.6 & $-$6.9 & $-$5.8 & $-$5.4 \\
 & Adjusted 95\% CI (mm) & $-$0.223, $-$0.137 & $-$0.127, $-$0.072 & $-$0.106, $-$0.058 & $-$0.095, $-$0.052 \\
 & GRU patients required to reach the RMSE of the fine-tuned model & 139 & $>$215 & $>$215 & -- \\
\addlinespace[3pt]
1360 ms & Chronos-2 base, fine-tuned (mm) & 1.678 & 1.634 & 1.607 & 1.576 \\
 & GRU (mm) & 1.870 & 1.735 & 1.684 & 1.645 \\
 & Difference (\%) & $-$10.2 & $-$5.8 & $-$4.6 & $-$4.2 \\
 & Adjusted 95\% CI (mm) & $-$0.259, $-$0.140 & $-$0.134, $-$0.073 & $-$0.107, $-$0.054 & $-$0.096, $-$0.047 \\
 & GRU patients required to reach the RMSE of the fine-tuned model & 119 & $>$215 & $>$215 & -- \\
\bottomrule
\end{tabular}
\par\smallskip\begin{minipage}{\linewidth}\footnotesize\raggedright CI, confidence interval of the paired difference; $>$215, not reached with all 215 training patients.\end{minipage}
\end{table}

The fine-tuned model reached with few patients the accuracy that the GRU reached only with many. The RMSE of the model fine-tuned on 22 patients (0.720, 1.343, and 1.678 mm at 480, 920, and 1360 ms) was lower than that of the GRU trained on 54 patients (0.761, 1.405, and 1.735 mm) and close to that of the GRU trained on 108 patients (0.722, 1.357, and 1.684 mm). When the GRU errors were interpolated on the logarithm of the number of patients, the GRU required approximately 113, 139, and 119 patients to reach the RMSE of the model fine-tuned on 22 patients at the three horizons, i.e., approximately five to six times as many. To reach the RMSE of the model fine-tuned on 54 patients, the GRU required approximately 193 patients at 480 ms and more than the 215 available patients at 920 and 1360 ms. The model fine-tuned on 108 patients, i.e., half of the training set, had a lower RMSE than the GRU trained on all 215 patients (by 2.5, 3.0, and 2.3\%; statistically significant), and the RMSE of the model fine-tuned on 54 patients was within 0.6\% of that of the GRU trained on all 215 patients (no statistically significant difference). Even with 22 patients, fine-tuning reduced the zero-shot RMSE by 24\% at 480 ms.

The error of both predictors continued to decrease as the number of training patients increased. From 108 to 215 patients, the RMSE of the fine-tuned model decreased by 3.9, 2.5, and 1.9\% and that of the GRU by 3.5, 3.0, and 2.3\% at the three horizons. With 22 patients, the fine-tuned model reached its best validation checkpoint after 500--2,500 of the 24,000 updates and the GRU after 700--1,120 of the 22,400 updates, so that validation-based checkpoint selection rather than the nominal schedule determined the performance. As for the P99, that of the fine-tuned model was lower than that of the GRU with 22 patients (by 5.2, 3.4, and 3.5\%; statistically significant) and was similar with 54 and 108 patients (differences of $-$1.6 to +0.4\%; Supplementary Table~S1). In summary, the fine-tuned model was more accurate than the GRU at every number of training patients, its advantage was largest when few patients were available, and with 22 patients it reached the accuracy of the GRU trained on approximately 113--139 patients.

\subsection{Model size and computational cost}

The small Chronos-2 model after fine-tuning reached 0.661, 1.253, and 1.585 mm, which was higher than the base model by 0.008, 0.007, and 0.009 mm (1.2, 0.6, and 0.6\%; statistically significant at 480 and 920 ms but not at 1360 ms). Relative to the GRU, its RMSE was lower by 0.033, 0.061, and 0.055 mm (4.7, 4.6, and 3.4\%; statistically significant) and its MAE by 7.3, 7.6, and 5.9\%, and its P99 was similar (differences of $-$1.0, +0.6, and $-$0.1\%; no statistically significant difference).

The costs are summarized in Table~4. The median latency for one forecast was 7.4 ms for the base model, 4.2 ms for the small model, and 1.7 ms for the GRU, and the peak GPU memory was 458, 109, and 6 MiB, respectively. Fine-tuning required approximately 43 min for the base model and 17 min for the small model. In summary, the small model retained most of the gain of fine-tuning at 23\% of the parameters and 57\% of the latency of the base model, whereas the GRU remained the least expensive predictor by a wide margin.

\begin{table}[tbp]
\centering
\caption{Computational cost of the Chronos-2 models and the GRU.}
\footnotesize
\begin{tabular}{>{\raggedright\arraybackslash}p{3.2cm}r>{\centering\arraybackslash}p{2.2cm}>{\centering\arraybackslash}p{2.0cm}>{\raggedright\arraybackslash}p{4.2cm}}
\toprule
\textbf{Model} & \textbf{Parameters} & \textbf{Peak GPU memory (MiB)} & \textbf{Latency (ms)} & \textbf{Training time (min)} \\
\midrule
Chronos-2 base, fine-tuned & 119,477,664 & 458 & 7.4 & 43 (24,000 updates) \\
Chronos-2 small, fine-tuned & 27,934,624 & 109 & 4.2 & 17 (24,000 updates) \\
Chronos-2 base, random initialization & 119,477,664 & Same architecture\textsuperscript{a} & Same architecture\textsuperscript{a} & 85 (48,000 updates) \\
GRU & 605,474 & 6 & 1.7 & 10--12 (validation-based stopping); 38 (22,400 updates)\textsuperscript{b} \\
\bottomrule
\end{tabular}
\par\smallskip\begin{minipage}{\linewidth}\footnotesize\raggedright \textsuperscript{a} Memory and latency were not measured separately for the randomly initialized model, which has the same architecture as the fine-tuned base model.\par\smallskip \textsuperscript{b} The first value is for the GRU of Section~2.3 and the second for the fixed schedule of Section~2.4. The training times include the time for validation and are therefore not a measure of the cost per update.\end{minipage}
\end{table}

\section{Discussion}

This study evaluated a pretrained time-series foundation model for respiratory signal prediction without respiratory training, after fine-tuning, and after training from random initialization, and compared it with extrapolation methods, classical regressors, and neural networks on a public database at prediction horizons of 480, 920, and 1360 ms. The results showed that fine-tuning on respiratory data made the foundation model the most accurate of the 12 compared prediction methods, and that its advantage over the GRU, which was the most accurate of the conventional predictors used in this study, increased from 4--6\% with all 215 training patients to 10--14\% with 22 patients.

The principal finding is that the fine-tuned foundation model required considerably fewer patients than a network trained from scratch to reach a given accuracy. With 22 patients, it reached the RMSE that the GRU reached with approximately 113, 139, and 119 patients at 480, 920, and 1360 ms, respectively, and the model fine-tuned on half of the training patients was more accurate than the GRU trained on all of them. This is presumably because the two approaches start from different points. A network trained from scratch must learn from the respiratory recordings alone both how a quasi-periodic signal evolves in general and what is specific to respiratory signals, whereas the pretrained model has already acquired the former from a large and diverse collection of time series, so that the respiratory data are required only for the latter. The comparison with random initialization supports this interpretation. The RMSE of the fine-tuned model was 13.5, 8.7, and 6.9\% lower than that of the same architecture trained on the same 215 patients without the pretrained weights, and the latter did not reach the accuracy of the GRU. With 215 training patients, a model of 119.5 million parameters is thus limited by the amount of respiratory data and not by computation, and it is the pretraining that allows this limitation to be overcome. In image recognition, models trained from random initialization have been reported to match pretrained models when sufficient data and training time are available \cite{r17}; this was not observed here, which is likely attributable to the much smaller size of the present training set relative to the model capacity.

From a practical point of view, the number of patients is often the limiting resource. Collecting and curating respiratory recordings from more than 100 patients is a considerable effort for a single institution, and it must be repeated when the monitoring device or the signal processing changes, whereas recordings from approximately 20 patients can be collected within a short period. The present results suggest the following for a medical physicist who considers such a predictor. If no respiratory data are available, the pretrained model can be used directly, with the expectation of an accuracy similar to that of classical methods and below that of a trained network. If recordings from even a small number of patients are available, fine-tuning appears preferable to both zero-shot use and training a network from scratch. In that situation, validation-based checkpoint selection is essential, because with 22 patients the model reached its best validation error within the first 2,500 updates; a part of the available patients must therefore be reserved for validation. Fine-tuning required approximately 43 min on a single consumer-grade GPU, and the small model offers a reasonable compromise when latency or memory is limited. The inference latency of 4--7 ms is short relative to the prediction horizons considered, but it requires a GPU and should be included in the latency budget of the delivery system. Conversely, when respiratory data are abundant, the gain over a recurrent network was moderate (4--6\% in RMSE), and it was obtained with a model of approximately 200 times as many parameters; in that situation, the GRU remains a reasonable choice.

The error of every predictor increased with the prediction horizon, and the relative advantage of the fine-tuned model over the GRU decreased from 5.9\% at 480 ms to 3.9\% at 1360 ms with all training patients, whereas with 22 patients it remained at 10\% or more at every horizon. The longest horizon of 1360 ms is longer than the several hundred milliseconds required to compensate for the system latency and, as mentioned in the Introduction, lies in the range in which a prediction can be utilized to anticipate irregular breathing. At this horizon, the RMSE of the fine-tuned model was 1.576 mm, which corresponded to 18\% of the breathing amplitude. However, this value is an average over all evaluated time points, and the segments with irregular breathing were not analyzed separately; how far in advance irregular breathing can actually be predicted remains to be investigated in a future study. Whether this accuracy is sufficient for a given application, and whether the differences between the predictors are clinically relevant, would require dosimetric or gating endpoints and were not addressed in this study. In addition, the error of the fine-tuned model had not saturated with the available data: it still decreased by 1.9--3.9\% when the number of patients was doubled from 108 to 215. A larger number of patients than was available here would thus be expected to reduce the error of both predictors further.

Although this study identified several key findings, certain limitations must be acknowledged. First, the signals used in this study are cleaner than those obtained during treatment. Following the processing of the previous study \cite{r5}, each record was smoothed as a whole; this operation uses values measured later than the time point being processed and is therefore not available in real-time treatment. When the same recordings were smoothed using past values only, the signal was delayed by approximately 240 ms and differed from the signal used in this study by 1.10 mm (root mean square), which exceeds the 480-ms RMSE of the most accurate model. The errors reported in this study are therefore likely smaller than those that would be obtained in actual treatment. Fortunately, every prediction method received identical input signals, so that the comparisons between the methods remain valid under this signal processing; nevertheless, re-evaluation with signals processed using past values only (causal processing) is required before clinical performance can be inferred. Second, in the experiment on the number of training patients, only the training patients were reduced. The checkpoints were still selected with all 84 validation patients, which a site with few patients would not have, and the training settings were those selected with the full training set; the errors at small numbers of patients may therefore be optimistic for both predictors, and a GRU whose settings are searched again for a small training set might require fewer patients than estimated here. Moreover, the number of patients required by the GRU was interpolated between four subset sizes with three repeats each and should be regarded as approximate, and of the predictors trained from scratch, only the GRU was trained on the reduced training sets, so that the number of patients required by the LSTM or the PatchTST was not examined. Third, the conventional predictors were local implementations whose settings were selected from a limited number of candidates, and only one family of foundation models (Chronos-2) was evaluated; therefore, the findings may not apply to other foundation models, and the results do not establish the best attainable performance of any model family. Fourth, the study used external surrogate signals with synthetic noise from a single public database acquired with one monitoring system, overlap between this database and the pretraining corpora could not be excluded, and latency was measured on a single GPU. Although these factors limit generalization, we believe that the present results are sufficient to evaluate the relative tendencies among the compared approaches.

Our plans for future work include re-evaluating the leading predictors with causally processed signals and validating them on recordings from our institution, where the number of patients required for fine-tuning can be examined prospectively. We also envision that one can adapt the fine-tuned model to an individual patient using the patient's earlier treatment fractions, which was outside the scope of this study.

\section{Conclusions}

It was confirmed that fine-tuning a pretrained time-series foundation model on respiratory data provides the most accurate of the 12 compared prediction methods at prediction horizons of 480, 920, and 1360 ms, with an RMSE 4--6\% lower than that of a GRU when all 215 training patients were used. Its advantage was largest when few patients were available: the model fine-tuned on 22 patients reached the accuracy of a GRU trained on approximately 113--139 patients, and the model fine-tuned on half of the training patients was more accurate than the GRU trained on all of them. Therefore, fine-tuning a foundation model can be a practical alternative to training a network from scratch for institutions with limited respiratory data, and fine-tuning is expected to be preferable to zero-shot use when respiratory recordings are available, even from a small number of patients.

\section*{Data availability}

This study used only RespDB, a publicly available database of anonymized respiratory signals \cite{r11}. No new patient data were collected for this study.

\section*{Conflict of interest}

The authors declare no conflicts of interest.

\section*{Funding}

This research received no external funding.

\clearpage
\section*{Supplementary material}
\setcounter{table}{0}
\renewcommand{\thetable}{S\arabic{table}}
\renewcommand{\tablename}{Supplementary Table}

{\footnotesize
\begin{longtable}{p{0.3cm}lccc}
\caption{Paired differences between prediction methods (mm) with Bonferroni-adjusted 95\% confidence intervals. Negative values favor the first-named method.}\\
\toprule
\multicolumn{2}{@{}l}{\textbf{Contrast and metric}} & \textbf{480 ms} & \textbf{920 ms} & \textbf{1360 ms} \\
\midrule
\endfirsthead
\toprule
\multicolumn{2}{@{}l}{\textbf{Contrast and metric}} & \textbf{480 ms} & \textbf{920 ms} & \textbf{1360 ms} \\
\midrule
\endhead
\bottomrule
\endfoot
\multicolumn{5}{@{}l}{Chronos-2 base, fine-tuned minus Chronos-2 base, zero-shot} \\*
 & RMSE & $-$0.292 ($-$0.362, $-$0.248) & $-$0.442 ($-$0.555, $-$0.372) & $-$0.488 ($-$0.616, $-$0.407) \\
 & MAE & $-$0.214 ($-$0.262, $-$0.183) & $-$0.341 ($-$0.412, $-$0.293) & $-$0.379 ($-$0.455, $-$0.325) \\
 & P99 & $-$0.844 ($-$1.099, $-$0.692) & $-$1.023 ($-$1.352, $-$0.817) & $-$1.264 ($-$1.871, $-$0.942) \\
\addlinespace[3pt]
\multicolumn{5}{@{}l}{Chronos-2 base, fine-tuned minus Chronos-2 base, random initialization} \\*
 & RMSE & $-$0.102 ($-$0.119, $-$0.087) & $-$0.119 ($-$0.143, $-$0.099) & $-$0.117 ($-$0.145, $-$0.094) \\
 & MAE & $-$0.080 ($-$0.093, $-$0.068) & $-$0.103 ($-$0.125, $-$0.085) & $-$0.109 ($-$0.136, $-$0.088) \\
 & P99 & $-$0.293 ($-$0.349, $-$0.244) & $-$0.191 ($-$0.265, $-$0.115) & $-$0.170 ($-$0.242, $-$0.105) \\
\addlinespace[3pt]
\multicolumn{5}{@{}l}{Chronos-2 base, fine-tuned minus GRU} \\*
 & RMSE & $-$0.041 ($-$0.052, $-$0.032) & $-$0.067 ($-$0.086, $-$0.051) & $-$0.064 ($-$0.085, $-$0.046) \\
 & MAE & $-$0.041 ($-$0.051, $-$0.033) & $-$0.076 ($-$0.096, $-$0.060) & $-$0.080 ($-$0.101, $-$0.063) \\
 & P99 & $-$0.042 ($-$0.086, $-$0.007) & +0.025 ($-$0.050, +0.117) & +0.001 ($-$0.069, +0.068) \\
\addlinespace[3pt]
\multicolumn{5}{@{}l}{Chronos-2 base, fine-tuned minus LSTM} \\*
 & RMSE & $-$0.049 ($-$0.063, $-$0.037) & $-$0.086 ($-$0.116, $-$0.063) & $-$0.088 ($-$0.125, $-$0.061) \\
 & MAE & $-$0.047 ($-$0.059, $-$0.037) & $-$0.086 ($-$0.112, $-$0.066) & $-$0.092 ($-$0.123, $-$0.069) \\
 & P99 & $-$0.064 ($-$0.115, $-$0.026) & $-$0.079 ($-$0.157, $-$0.010) & $-$0.092 ($-$0.205, $-$0.009) \\
\addlinespace[3pt]
\multicolumn{5}{@{}l}{Chronos-2 base, fine-tuned minus PatchTST} \\*
 & RMSE & $-$0.053 ($-$0.065, $-$0.043) & $-$0.086 ($-$0.108, $-$0.068) & $-$0.091 ($-$0.120, $-$0.068) \\
 & MAE & $-$0.049 ($-$0.059, $-$0.039) & $-$0.092 ($-$0.116, $-$0.074) & $-$0.103 ($-$0.132, $-$0.080) \\
 & P99 & $-$0.087 ($-$0.132, $-$0.045) & $-$0.003 ($-$0.096, +0.121) & $-$0.026 ($-$0.105, +0.052) \\
\addlinespace[3pt]
\multicolumn{5}{@{}l}{Fine-tuned, 22 patients minus GRU, 22 patients} \\*
 & RMSE & $-$0.117 ($-$0.142, $-$0.096) & $-$0.176 ($-$0.223, $-$0.137) & $-$0.191 ($-$0.259, $-$0.140) \\
 & MAE & $-$0.114 ($-$0.137, $-$0.096) & $-$0.188 ($-$0.235, $-$0.150) & $-$0.206 ($-$0.272, $-$0.156) \\
 & P99 & $-$0.132 ($-$0.196, $-$0.075) & $-$0.157 ($-$0.257, $-$0.067) & $-$0.193 ($-$0.333, $-$0.048) \\
\addlinespace[3pt]
\multicolumn{5}{@{}l}{Fine-tuned, 54 patients minus GRU, 54 patients} \\*
 & RMSE & $-$0.060 ($-$0.078, $-$0.045) & $-$0.096 ($-$0.127, $-$0.072) & $-$0.101 ($-$0.134, $-$0.073) \\
 & MAE & $-$0.066 ($-$0.083, $-$0.053) & $-$0.106 ($-$0.138, $-$0.082) & $-$0.115 ($-$0.151, $-$0.086) \\
 & P99 & $-$0.034 ($-$0.100, +0.036) & $-$0.060 ($-$0.143, +0.010) & $-$0.085 ($-$0.155, $-$0.023) \\
\addlinespace[3pt]
\multicolumn{5}{@{}l}{Fine-tuned, 108 patients minus GRU, 108 patients} \\*
 & RMSE & $-$0.042 ($-$0.057, $-$0.031) & $-$0.079 ($-$0.106, $-$0.058) & $-$0.077 ($-$0.107, $-$0.054) \\
 & MAE & $-$0.045 ($-$0.058, $-$0.035) & $-$0.087 ($-$0.113, $-$0.067) & $-$0.091 ($-$0.122, $-$0.067) \\
 & P99 & $-$0.033 ($-$0.085, +0.008) & $-$0.003 ($-$0.079, +0.072) & +0.020 ($-$0.043, +0.082) \\
\addlinespace[3pt]
\multicolumn{5}{@{}l}{Fine-tuned, 215 patients minus GRU, 215 patients (fixed schedule)} \\*
 & RMSE & $-$0.044 ($-$0.057, $-$0.033) & $-$0.071 ($-$0.095, $-$0.052) & $-$0.069 ($-$0.096, $-$0.047) \\
 & MAE & $-$0.045 ($-$0.057, $-$0.035) & $-$0.078 ($-$0.101, $-$0.060) & $-$0.081 ($-$0.108, $-$0.061) \\
 & P99 & $-$0.050 ($-$0.107, $-$0.012) & $-$0.005 ($-$0.085, +0.076) & $-$0.017 ($-$0.118, +0.068) \\
\addlinespace[3pt]
\multicolumn{5}{@{}l}{Fine-tuned, 108 patients minus GRU, 215 patients (fixed schedule)} \\*
 & RMSE & $-$0.017 ($-$0.029, $-$0.008) & $-$0.039 ($-$0.057, $-$0.024) & $-$0.038 ($-$0.059, $-$0.020) \\
 & MAE & $-$0.026 ($-$0.036, $-$0.018) & $-$0.055 ($-$0.073, $-$0.040) & $-$0.057 ($-$0.083, $-$0.039) \\
 & P99 & +0.035 ($-$0.018, +0.083) & +0.088 (+0.006, +0.197) & +0.086 (+0.014, +0.180) \\
\addlinespace[3pt]
\multicolumn{5}{@{}l}{Fine-tuned, 54 patients minus GRU, 215 patients (fixed schedule)} \\*
 & RMSE & +0.004 ($-$0.009, +0.015) & $-$0.008 ($-$0.027, +0.007) & $-$0.010 ($-$0.027, +0.006) \\
 & MAE & $-$0.011 ($-$0.021, $-$0.003) & $-$0.025 ($-$0.041, $-$0.011) & $-$0.027 ($-$0.045, $-$0.012) \\
 & P99 & +0.101 (+0.040, +0.169) & +0.093 (+0.018, +0.165) & +0.062 ($-$0.004, +0.135) \\
\addlinespace[3pt]
\multicolumn{5}{@{}l}{Chronos-2 small, fine-tuned minus Chronos-2 base, fine-tuned} \\*
 & RMSE & +0.008 (+0.005, +0.011) & +0.007 (+0.001, +0.012) & +0.009 ($-$0.002, +0.020) \\
 & MAE & +0.005 (+0.003, +0.008) & +0.007 (+0.002, +0.011) & +0.012 (+0.004, +0.019) \\
 & P99 & +0.020 (+0.006, +0.032) & +0.001 ($-$0.028, +0.028) & $-$0.007 ($-$0.052, +0.046) \\
\addlinespace[3pt]
\multicolumn{5}{@{}l}{Chronos-2 small, fine-tuned minus GRU} \\*
 & RMSE & $-$0.033 ($-$0.043, $-$0.025) & $-$0.061 ($-$0.077, $-$0.047) & $-$0.055 ($-$0.071, $-$0.041) \\
 & MAE & $-$0.036 ($-$0.045, $-$0.029) & $-$0.069 ($-$0.085, $-$0.056) & $-$0.068 ($-$0.085, $-$0.054) \\
 & P99 & $-$0.022 ($-$0.061, +0.008) & +0.026 ($-$0.037, +0.099) & $-$0.006 ($-$0.066, +0.068) \\
\end{longtable}
}
{\footnotesize The intervals were adjusted within each type of comparison (three to nine contrasts); the contrasts at 215 patients and between different numbers of patients were adjusted together for 39 comparisons.\par}

\begin{table}[H]
\centering
\caption{Patient-equal mean of the amplitude-normalized RMSE (\%) of the 12 prediction methods.}
\small
\begin{tabular}{lccc}
\toprule
\textbf{Method} & \textbf{480 ms} & \textbf{920 ms} & \textbf{1360 ms} \\
\midrule
Last value (no prediction) & 26.1 & 43.0 & 52.5 \\
Linear extrapolation & 20.5 & 40.2 & 52.4 \\
Chronos-2 base, zero-shot & 10.7 & 18.9 & 22.9 \\
Ridge regression & 13.0 & 25.6 & 29.3 \\
Extra Trees & 11.1 & 18.1 & 21.3 \\
MLP & 9.0 & 16.6 & 20.0 \\
PatchTST & 8.1 & 15.1 & 18.7 \\
LSTM & 8.0 & 15.0 & 18.6 \\
GRU & 7.9 & 14.9 & 18.4 \\
Chronos-2 base, random initialization & 8.7 & 15.5 & 19.0 \\
Chronos-2 small, fine-tuned & 7.5 & 14.1 & 17.7 \\
Chronos-2 base, fine-tuned & 7.4 & 14.1 & 17.6 \\
\bottomrule
\end{tabular}
\end{table}


\begin{thebibliography}{99}
\small
\bibitem{r1} Keall PJ, Mageras GS, Balter JM, et al. The management of respiratory motion in radiation oncology report of AAPM Task Group 76. \textit{Med Phys.} 2006;33(10):3874--3900. doi:\href{https://doi.org/10.1118/1.2349696}{\nolinkurl{10.1118/1.2349696}}

\bibitem{r2} Bertholet J, Knopf A, Eiben B, et al. Real-time intrafraction motion monitoring in external beam radiotherapy. \textit{Phys Med Biol.} 2019;64(15):15TR01. doi:\href{https://doi.org/10.1088/1361-6560/ab2ba8}{\nolinkurl{10.1088/1361-6560/ab2ba8}}

\bibitem{r3} Jeong S, Cheon W, Cho S, Han Y. Clinical applicability of deep learning-based respiratory signal prediction models for four-dimensional radiation therapy. \textit{PLoS One.} 2022;17(10):e0275719. doi:\href{https://doi.org/10.1371/journal.pone.0275719}{\nolinkurl{10.1371/journal.pone.0275719}}

\bibitem{r4} Pohl M, Uesaka M, Takahashi H, Demachi K, Bhusal Chhatkuli R. Real-time respiratory motion forecasting with online learning of recurrent neural networks for accurate targeting in externally guided radiotherapy. \textit{Comput Methods Programs Biomed.} 2025. doi:\href{https://doi.org/10.1016/j.cmpb.2025.108828}{\nolinkurl{10.1016/j.cmpb.2025.108828}}

\bibitem{r5} Wimmert L, Nielsen M, Madesta F, Gauer T, Hofmann C, Werner R. Benchmarking machine learning-based real-time respiratory signal predictors in 4D SBRT. \textit{Med Phys.} 2024;51(5):3173--3183. doi:\href{https://doi.org/10.1002/mp.17038}{\nolinkurl{10.1002/mp.17038}}

\bibitem{r6} Sharp GC, Jiang SB, Shimizu S, Shirato H. Prediction of respiratory tumour motion for real-time image-guided radiotherapy. \textit{Phys Med Biol.} 2004;49(3):425--440. doi:\href{https://doi.org/10.1088/0031-9155/49/3/006}{\nolinkurl{10.1088/0031-9155/49/3/006}}

\bibitem{r7} Krauss A, Nill S, Oelfke U. The comparative performance of four respiratory motion predictors for real-time tumour tracking. \textit{Phys Med Biol.} 2011;56(16):5303--5317. doi:\href{https://doi.org/10.1088/0031-9155/56/16/015}{\nolinkurl{10.1088/0031-9155/56/16/015}}

\bibitem{r8} Lin H, Shi C, Wang B, Chan MF, Tang X, Ji W. Towards real-time respiratory motion prediction based on long short-term memory neural networks. \textit{Phys Med Biol.} 2019;64(8):085010. doi:\href{https://doi.org/10.1088/1361-6560/ab13fa}{\nolinkurl{10.1088/1361-6560/ab13fa}}

\bibitem{r9} Ansari AF, Shchur O, Küken J, et al. Chronos-2: from univariate to universal forecasting. \href{https://arxiv.org/abs/2510.15821}{arXiv:2510.15821}; 2025.

\bibitem{r10} Das A, Kong W, Sen R, Zhou Y. A decoder-only foundation model for time-series forecasting. In: \textit{Proceedings of the 41st International Conference on Machine Learning (ICML)}. PMLR 235:10148--10167; 2024.

\bibitem{r11} Wimmert L, Madesta F, Gauer T, Werner R. RespDB -- a respiratory signal database (version 1.0.1). 2024. doi:\href{https://doi.org/10.25592/uhhfdm.17691}{\nolinkurl{10.25592/uhhfdm.17691}}

\bibitem{r12} Geurts P, Ernst D, Wehenkel L. Extremely randomized trees. \textit{Mach Learn.} 2006;63:3--42. doi:\href{https://doi.org/10.1007/s10994-006-6226-1}{\nolinkurl{10.1007/s10994-006-6226-1}}

\bibitem{r13} Nie Y, Nguyen NH, Sinthong P, Kalagnanam J. A time series is worth 64 words: long-term forecasting with transformers. In: \textit{International Conference on Learning Representations (ICLR)}; 2023. \href{https://arxiv.org/abs/2211.14730}{arXiv:2211.14730}

\bibitem{r14} Hochreiter S, Schmidhuber J. Long short-term memory. \textit{Neural Comput.} 1997;9(8):1735--1780. doi:\href{https://doi.org/10.1162/neco.1997.9.8.1735}{\nolinkurl{10.1162/neco.1997.9.8.1735}}

\bibitem{r15} Cho K, van Merriënboer B, Gulcehre C, et al. Learning phrase representations using RNN encoder--decoder for statistical machine translation. In: \textit{Proceedings of the 2014 Conference on Empirical Methods in Natural Language Processing (EMNLP)}; 2014:1724--1734. doi:\href{https://doi.org/10.3115/v1/D14-1179}{\nolinkurl{10.3115/v1/D14-1179}}

\bibitem{r16} IPMI-ICNS-UKE. respiratory-motion-prediction: source code and trained models of the benchmark of respiratory signal predictors [software repository]. \url{https://github.com/IPMI-ICNS-UKE/respiratory-motion-prediction} (accessed November 27, 2026).

\bibitem{r17} He K, Girshick R, Dollár P. Rethinking ImageNet pre-training. In: \textit{Proceedings of the IEEE/CVF International Conference on Computer Vision (ICCV)}; 2019:4918--4927.
\end{thebibliography}
\end{document}